\documentclass[a4paper,11pt]{article}
\usepackage{jheppub}
\usepackage{booktabs}
\usepackage{multirow}
\usepackage{xcolor}
\usepackage{amssymb}
\usepackage{orcidlink}
\definecolor{bpA}{HTML}{EB6834}\definecolor{bpB}{HTML}{E87BA4}\definecolor{bpC}{HTML}{1BAF7A}\definecolor{bpD}{HTML}{2B2B29}

\title{DUNE and the Nature of Neutrinos}

\author[a]{Werner Rodejohann \orcidlink{0000-0003-1688-1028}}
\author[b]{Xun-Jie Xu \orcidlink{0000-0003-3181-1386}}
\author[c]{and Carlos E.\ Yaguna \orcidlink{0000-0003-1128-2202}\footnote{Corresponding author.}}

\affiliation[a]{Max-Planck-Institut für Kernphysik, 
Postfach 103980, D-69029 Heidelberg, Germany}
\affiliation[b]{Institute of High Energy Physics, Chinese Academy of Sciences, Beijing 100049, China}
\affiliation[c]{Escuela de Fisica, Universidad Pedagogica y Tecnologica de Colombia, Avenida Central del Norte 39-115, Tunja, Colombia}

\emailAdd{carlos.yaguna@uptc.edu.co}

\abstract{Whether neutrinos are Dirac or Majorana particles is tied to the origin of their masses and to the conservation of lepton number, but the standard probe, neutrinoless double beta decay, can only establish the Majorana case. In the presence of general neutrino interactions (GNIs) that conserve lepton flavor, part of the space of possible electron recoil spectra in neutrino--electron scattering can only be reached by Dirac neutrinos, so that a measurement of the spectrum can establish the Dirac nature of neutrinos. Current CHARM-II and MINERvA data cannot yet decide: they are consistent with Majorana neutrinos, but also allow a large region of that space that only Dirac neutrinos can reach. We show that, in practice, the spectrum must be measured with both neutrinos and antineutrinos of the same flavor: with a single beam polarity, the part of the spectrum that only Dirac neutrinos can produce is almost exactly mimicked by changes allowed for Majorana neutrinos. Solar and reactor experiments, which detect only neutrinos or only antineutrinos, are therefore much less sensitive, despite their large statistics. The DUNE near detector, with large samples in both horn polarities and event-by-event reconstruction of the inelasticity, is the only planned facility able to make such a measurement: with two-parameter confidence regions, it would exclude Majorana neutrinos over $90\%$ ($71\%$) of the Dirac-only region allowed by current spectral data at 90\% confidence level ($5\sigma$). We also derive updated bounds on the individual couplings, the first to include MINERvA data, and discuss what a positive signal at DUNE would imply without the assumption of lepton-flavor conservation.}


\begin{document}
\maketitle

\section{Introduction}
\label{sec:intro}

Whether neutrinos are Dirac or Majorana particles remains one of the central open questions in particle physics. The most sensitive probe is neutrinoless double beta decay, whose observation would establish the Majorana nature of neutrinos~\cite{Agostini:2022zub,Rodejohann:2011mu}. Its non-observation, on the other hand, would not establish that neutrinos are Dirac particles, since the rate depends on unknown parameters and may be strongly suppressed, within the standard mechanism or by additional contributions. In lepton-number-conserving processes mediated by the Standard Model (SM) $V-A$ interactions, all differences between Dirac and Majorana neutrinos are suppressed by powers of $m_\nu/E$, the ``practical Dirac--Majorana confusion theorem''~\cite{Kayser:1981nw,Shrock:1982sc,Kayser:1982br}.

This conclusion no longer holds if neutrinos have interactions beyond the SM $V-A$ interactions. As first pointed out by Rosen~\cite{Rosen:1982pj}, flavor-diagonal vector and tensor bilinears vanish identically for Majorana neutrinos, so that fewer Lorentz structures contribute to neutrino--electron scattering for Majorana than for Dirac neutrinos. The shape of the electron recoil spectrum can therefore discriminate between the two cases and, unlike neutrinoless double beta decay~\cite{Schechter:1981bd,Duerr:2011zd}, can establish the Dirac nature of neutrinos. In a previous work~\cite{Rodejohann:2017vup} we revisited this idea for the most general Lorentz-invariant interactions, known as General Neutrino Interactions (GNIs)~\cite{Lindner:2016wff}. We introduced two normalized spectral parameters $(X,Y)$, which fully characterize the difference between Dirac and Majorana neutrinos in relativistic scattering, derived the regions accessible to each, and showed that CHARM-II~\cite{Vilain:1993kd} and TEXONO~\cite{Deniz:2009mu} data allowed both possibilities. The effect of finite neutrino masses, neglected there, was later computed in ref.~\cite{Marquez:2024tmc}.

GNIs have since been constrained with neutrino--electron scattering data~\cite{Lindner:2018kjo,Khan:2019jvr,Escrihuela:2021mwq,Celestino-Ramirez:2025gni}, and their study at the DUNE near detector has been proposed~\cite{Bischer:2018zcz,Melas:2023olz}. Ref.~\cite{Bischer:2018zcz} stressed that, if lepton flavor is not conserved, all such signatures may arise from couplings allowed for Majorana neutrinos, since off-diagonal vector and tensor couplings are possible for them and the flavor of the outgoing neutrino is not observed. The test therefore requires lepton-flavor-conserving GNIs, which we assume in most of this work.

Since our previous analysis, the experimental situation has changed in two ways. First, new measurements of neutrino--electron scattering have become available. MINERvA has measured the electron energy spectrum in both the neutrino and antineutrino modes of the NuMI medium-energy beam~\cite{MINERvA:2019hhc,MINERvA:2022vmb}, providing for the first time since CHARM-II a $\nu_\mu e$ sample in both polarities. In addition, Borexino, Super-Kamiokande and liquid-xenon dark matter detectors have measured solar-neutrino--electron scattering with high statistics or at new energies~\cite{BOREXINO:2018ohr,Super-Kamiokande:2023jbt,PandaX:2024pp,PandaX:2026pp}. Second, upcoming experiments will collect much larger samples. The DUNE near detector will record $\mathcal{O}(10^4)$ neutrino--electron events in each horn polarity~\cite{Marshall:2019vdy,DUNE:2021tad}. Hyper-Kamiokande, JUNO, next-generation xenon detectors and short-baseline reactor experiments such as CLOUD, TAO and DANSS will measure neutrino--electron scattering with solar and reactor neutrinos~\cite{Hyper-Kamiokande:2018ofw,JUNO:2015zny,DARWIN:2016hyl,XLZD:2024nsu,Delgadillo:2026ees}. None of the new data has yet been used for the Dirac--Majorana test, and the reach of the upcoming experiments has not been assessed.

In this work we apply the Dirac--Majorana test to these data and assess the reach of upcoming experiments. We also improve on the analysis of ref.~\cite{Rodejohann:2017vup} in one respect. There, the normalization of the cross section was fixed to its SM value for simplicity; here we treat it as a free parameter, as appropriate when new interactions modify the overall rate as well as the shape of the spectrum. This also makes the results independent of flux normalizations.

We reach four main conclusions. First, the test in practice requires neutrinos \emph{and} antineutrinos of the same flavor: with a free normalization, in a single polarity the spectral term that only Dirac neutrinos can produce is almost exactly degenerate with a change of the terms allowed for Majorana neutrinos, a feature that the fixed normalization of ref.~\cite{Rodejohann:2017vup} had hidden (section~\ref{sec:degeneracy}). Second, available data (CHARM-II and the two MINERvA samples) cannot yet decide: they are consistent with Majorana neutrinos, but also allow a large region that only Dirac neutrinos can reach (section~\ref{sec:current}). Third, solar and reactor experiments, even with next-generation statistics, would need a tensor coupling at least as large as current bounds allow (section~\ref{sec:other}). Finally, the DUNE near detector, running in both polarities, would exclude Majorana neutrinos at $5\sigma$ over most of the Dirac-only region allowed by current spectral data (section~\ref{sec:dune}).

The paper is organized as follows. In section~\ref{sec:formalism} we review the formalism and the regions of the $(X,Y)$ plane accessible to Dirac and Majorana neutrinos, and discuss the assumptions under which a measurement of $X>0$ implies Dirac neutrinos. In section~\ref{sec:degeneracy} we show that, for a single beam polarity (neutrinos or antineutrinos), the Dirac-only term in the recoil spectrum can be mimicked by a change of the two terms allowed for Majorana neutrinos, and that combining neutrinos and antineutrinos removes this degeneracy. Section~\ref{sec:current} presents a fit of the CHARM-II and MINERvA neutrino and antineutrino data, together with bounds on the individual couplings. In section~\ref{sec:other} we estimate, using a tensor coupling as a benchmark, the sensitivity of solar-neutrino measurements (Super-Kamiokande, Hyper-Kamiokande, JUNO and xenon detectors) and of the reactor experiments CLOUD, TAO and DANSS. Section~\ref{sec:dune} is devoted to the DUNE near detector: we describe our modeling of the detector, derive its expected sensitivity to $X$ and its robustness against the main experimental assumptions, and present benchmark points with explicit sets of couplings. In section~\ref{sec:beyond} we discuss what a positive $X$ would imply without the assumption of lepton-flavor conservation, and we conclude in section~\ref{sec:conclusions}.

\section{Formalism}
\label{sec:formalism}

We follow the notation of ref.~\cite{Rodejohann:2017vup}. The most general Lorentz-invariant interaction of neutrinos with electrons can be written as
\begin{equation}
\mathcal{L} \supset \frac{G_F}{\sqrt{2}} \sum_{a=S,P,V,A,T} \bar\nu\,\Gamma^a\nu\,\big[\bar e\,\Gamma^a (C_a + \bar D_a i\gamma^5) e\big]\,,
\qquad
\Gamma^a=\{1,\,i\gamma^5,\,\gamma^\mu,\,\gamma^\mu\gamma^5,\,\sigma^{\mu\nu}\}\,,
\label{eq:L}
\end{equation}
with $D_a=\bar D_a$ for $a=S,P,T$ and $D_a = i\bar D_a$ for $a=V,A$. The SM corresponds to $C_V=g_V$, $D_V=-g_A$, $C_A=g_A$, $D_A=-g_V$ (Dirac neutrinos) with $g_V=-\tfrac12+2s_W^2$, $g_A=-\tfrac12$ for $\nu_\mu$ (and $g_{V,A}\to g_{V,A}+1$ for $\nu_e$). For Majorana neutrinos the flavor-diagonal vector and tensor bilinears vanish,
\begin{equation}
C_V = D_V = C_T = D_T = 0 \qquad\text{(Majorana)}\,,
\label{eq:majorana}
\end{equation}
while the remaining couplings are doubled; the SM cross section is the same in both cases, in the limit of vanishing neutrino masses.

The differential cross section for $\nu + e\to\nu+e$ as a function of the electron recoil energy $T$ is
\begin{equation}
\frac{d\sigma}{dT} = \frac{G_F^2 m_e}{2\pi}\Big[A + 2B\,(1-y) + C\,(1-y)^2 + D\,\frac{m_e T}{4E_\nu^2}\Big]\,,\qquad y\equiv \frac{T}{E_\nu}\,,
\label{eq:xsec}
\end{equation}
and for antineutrinos $A\leftrightarrow C$. The coefficients $A,B,C,D$ are quadratic functions of the couplings, which we take to be real~\cite{Rodejohann:2017vup}. With $s\equiv\tfrac18\big(C_S^2+D_S^2+C_P^2+D_P^2\big)$, the first three are
\begin{align}
A &= \tfrac14\big(C_V-D_V+C_A-D_A\big)^2 + s + C_T^2 + D_T^2 + \tfrac12 C_T\,(C_P-C_S) + \tfrac12 D_T\,(D_P-D_S)\,,\nonumber\\
B &= -s + C_T^2 + D_T^2\,,\label{eq:B}\\
C &= \tfrac14\big(C_A+D_A-C_V-D_V\big)^2 + s + C_T^2 + D_T^2 - \tfrac12 C_T\,(C_P-C_S) - \tfrac12 D_T\,(D_P-D_S)\,.\nonumber
\end{align}
We will mostly use eq.~\eqref{eq:B}
and the fact that, in the absence of scalar, pseudoscalar and tensor interactions, $A=4g_L^2$, $C=4g_R^2$, $B=0$, with $g_{L,R}=(g_V\pm g_A)/2$. For relativistic scattering the $D$ term is negligible and the spectrum depends on $(A,B,C)$ only, i.e.\ on an overall normalization $R\equiv\sqrt{A^2+B^2+C^2}$ and on
\begin{equation}
X \equiv \frac{B}{R}\,,\qquad Y\equiv\frac{A-C}{R}\,.
\label{eq:XY}
\end{equation}
Since $R>0$, the sign of $X$ is that of $B$. In what follows, a subscript indicates the channel: $(X_{\mu e},Y_{\mu e})$ for $\nu_\mu e$ and $(X_{ee},Y_{ee})$ for $\nu_e e$ scattering, which differ because the SM charged current contributes to the latter. We mostly focus on the $\nu_\mu e$ channel, which can be probed with accelerator beams, and comment on the $\nu_e e$ channel in section~\ref{sec:other}.

For arbitrary couplings $X$ and $Y$ satisfy~\cite{Rodejohann:2017vup}
\begin{align}
\text{Dirac:}&\qquad 3X^2+Y^2\le 1\,,\label{eq:dirac}\\
\text{Majorana:}&\qquad 2X^2+(Y+X)^2\le1\,,\quad 2X^2+(Y-X)^2\le1\quad\text{and}\quad X\le 0\,.\label{eq:maj}
\end{align}
\begin{figure}[t!]
\centering
\includegraphics[width=0.82\textwidth]{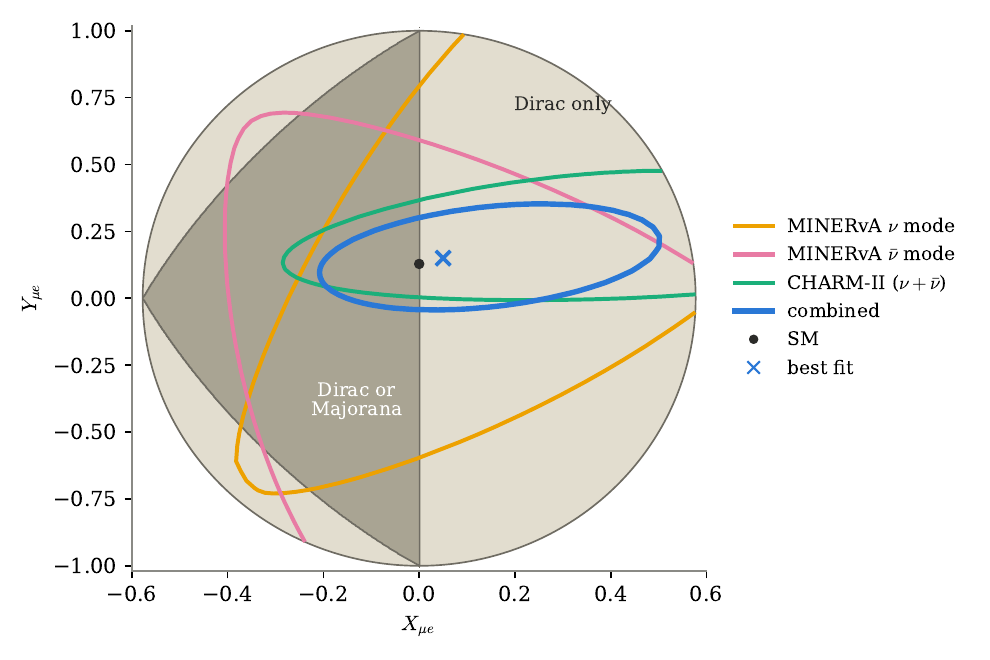}
\caption{The $(X_{\mu e},Y_{\mu e})$ plane. The light region can only be reached by Dirac neutrinos, the dark region by both Dirac and Majorana neutrinos; the black dot is the SM. The colored lines show the current 90\% C.L.\ constraints discussed in section~\ref{sec:current}, from MINERvA in neutrino mode (yellow) and antineutrino mode (magenta), from CHARM-II (green) and from all data combined (blue; the cross marks the best fit). Regions reaching the edge of the light ellipse are bounded by the physical region~\eqref{eq:dirac}.}
\label{fig:current}
\end{figure}
These regions are shown in figure~\ref{fig:current}: the Dirac region~\eqref{eq:dirac} is the full ellipse, and the Majorana region~\eqref{eq:maj} is the dark area at $X\le0$; the light area can only be reached by Dirac neutrinos. As follows from eq.~\eqref{eq:B}, scalar and pseudoscalar couplings contribute negatively to $B$, vector and axial couplings do not contribute to it, and tensor couplings, which vanish for Majorana neutrinos, contribute positively. In the SM, $B=0$, so that $X=0$ and $Y=(g_L^2-g_R^2)/\sqrt{g_L^4+g_R^4}$; for $\nu_\mu e$ scattering and the low-energy value $s_W^2=0.2386$, this gives $Y_{\mu e}=0.128$. The SM thus lies on the line $X=0$, at the boundary of the Majorana region. Changing the vector and axial couplings moves the point along this line, and scalar and pseudoscalar couplings move it to $X<0$. Only a tensor coupling can move it into the part of the Dirac-only region that matters here, at $X>0$.

These statements rely on two assumptions, which we adopt in what follows. First, the new interactions conserve lepton flavor. For Majorana neutrinos only the flavor-diagonal vector and tensor couplings vanish; off-diagonal ones are antisymmetric in flavor but allowed~\cite{Khan:2019jvr}, and since the flavor of the outgoing neutrino is not observed they can mimic the Dirac-only region~\cite{Bischer:2018zcz}. Flavor-conserving interactions are the standard setting of GNI analyses, and for Majorana neutrinos the off-diagonal alternative requires interactions that violate lepton number as well as lepton flavor, which cannot arise from dimension-six operators without additional fields~\cite{Bischer:2018zcz}. Second, the outgoing invisible particle is a light neutrino, and no further particles are emitted. Under these assumptions, a measurement of $X>0$ would establish that neutrinos are Dirac particles; we return to the general case in section~\ref{sec:beyond}.

As is common in studies of general and non-standard neutrino interactions, we treat the couplings of eq.~\eqref{eq:L} as phenomenological parameters at low energies, without imposing $SU(2)_L$ invariance. In gauge-invariant completions they are in general related to interactions of charged leptons, which can lead to additional constraints~\cite{Gavela:2008ra,Farzan:2015doa}. Likewise, we consider laboratory constraints only; cosmological considerations are briefly discussed in section~\ref{sec:bench}.

\section{Complementarity of neutrino and antineutrino data}
\label{sec:degeneracy}
With a free normalization of the cross section, a measurement in a single beam polarity, with neutrinos or with antineutrinos, has very limited sensitivity to $X>0$, whereas the combination of both polarities has full sensitivity. The reason is that, in a single polarity, the term in the spectrum that only Dirac neutrinos can produce is almost exactly reproduced by a change of the other terms, which are allowed for Majorana neutrinos.

With $u\equiv1-y$, the neutrino spectrum is $A+2Bu+Cu^2$, a quadratic polynomial in $u$ with three coefficients fixed by the couplings: a constant term $A$, a linear term $2B$ and a quadratic term $C$. Only the linear term distinguishes the two cases, since $B>0$ (i.e.\ $X>0$) is impossible for Majorana neutrinos. The question is therefore whether a measured spectrum can tell the linear term apart from the constant and quadratic ones. Since the normalization $R$ is a free parameter of the general framework, only the shape of the spectrum carries information. Over the physical range $0\le u\le1$, however, the linear function $2u$ is very well approximated by a combination of a constant and a quadratic term. Minimizing $\int_0^1 du\,(2u-a-bu^2)^2$ gives
\begin{equation}
2u \simeq \tfrac38 + \tfrac{15}{8}u^2\,,
\label{eq:degeneracy}
\end{equation}
with a residual $r(u)=2u-\tfrac38-\tfrac{15}{8}u^2$ satisfying $\int_0^1du\,r^2=1/48$, to be compared with $\int_0^1du\,(2u)^2=4/3$: the root mean square of the residual is only $1/8=12.5\%$ of that of $2u$ (it is $11\%$ if the SM event density is used as a weight). Moreover, $\int_0^1 du\,(\tfrac38+\tfrac{15}{8}u^2)=\int_0^1du\,2u$, so the total rate is also preserved. Hence a neutrino spectrum with $B>0$ is reproduced, up to a small distortion and with the same rate, by $B'=0$, $A'=A+\tfrac38B$, $C'=C+\tfrac{15}8B$, a point with $X'=0$ which is compatible with Majorana neutrinos. In other words, a neutrino-only measurement cannot tell whether the spectrum contains a Dirac-only term or simply slightly different values of $A$ and $C$.

\begin{figure}[t]
\centering
\includegraphics[width=0.85\textwidth]{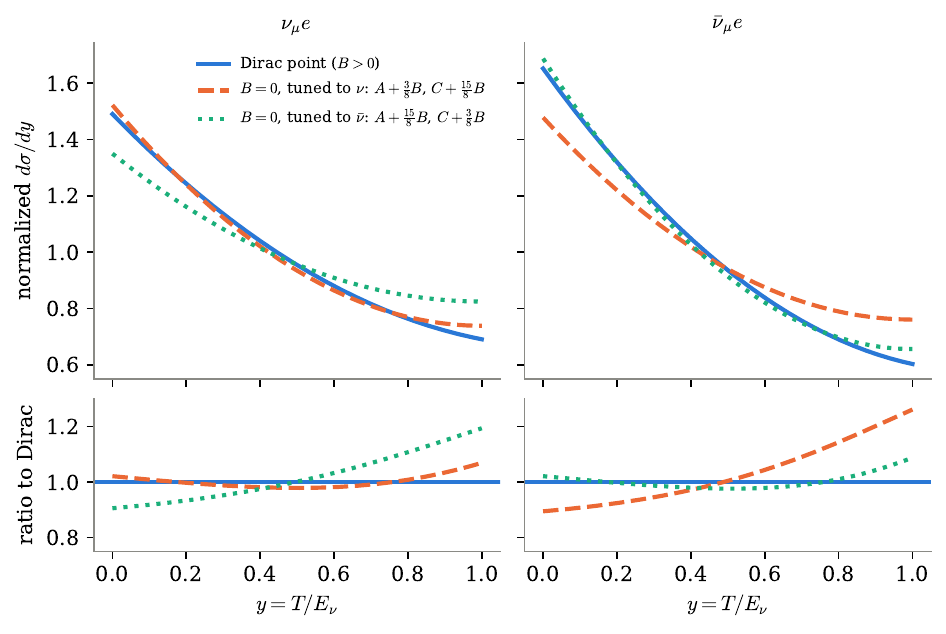}
\caption{Normalized $y$ distributions for $\nu_\mu e$ (left) and $\bar\nu_\mu e$ (right) scattering at the benchmark point with $C_T=0.20$ of table~\ref{tab:bench} ($X_{\mu e}=0.144$, solid), and for two Majorana-compatible points with $B=0$: one tuned to reproduce the neutrino spectrum, eq.~\eqref{eq:degeneracy} (dashed), and one tuned to reproduce the antineutrino spectrum (dotted). The lower panels show the ratios to the Dirac spectrum. Each polarity alone can be mimicked, but no single $B=0$ point reproduces both.}
\label{fig:degeneracy}
\end{figure}

The same holds for antineutrinos alone. In the antineutrino spectrum $C+2Bu+Au^2$ the roles of $A$ and $C$ are interchanged, and the Dirac term is reproduced equally well by $B''=0$, $A''=A+\tfrac{15}8B$, $C''=C+\tfrac38B$. The two mimicking points are, however, different: the shifts that reproduce the neutrino spectrum act on the wrong terms of the antineutrino spectrum, and vice versa, leaving in each case a residual of $96\%$ of the $B$ structure. Even the best common point with $B=0$, fitted to both spectra simultaneously (with equal weights, $A\to A+\tfrac{45}{56}B$ and $C\to C+\tfrac{45}{56}B$), leaves a residual of $31\%$. Since both polarities share the same $(A,B,C)$, no single point with $B=0$ can reproduce the two spectra at once, and a combined measurement removes the degeneracy. This remains true if the neutrino and antineutrino normalizations are independent, as at DUNE with a free flux: the two mimicking points shift the ratio $C/A$, which determines the shape of each spectrum, in opposite directions, $C'/A'>C/A$ for neutrinos and $C''/A''<C/A$ for antineutrinos (for $1/5<C/A<5$, which includes the SM value and the region of interest). Figure~\ref{fig:degeneracy} illustrates this for one of the benchmark points of section~\ref{sec:dune}.

Since the degeneracy is not exact, a single polarity retains some sensitivity. At DUNE, however, matching the precision of the combined measurement with neutrinos alone would require about 14 times longer running if the uncertainty scales as $N^{-1/2}$, and longer still once the uncorrelated systematic uncertainty is included (section~\ref{sec:dune}). The mimicking points also have, in general, a different normalization, $R'\neq R$. This is why the degeneracy did not appear in ref.~\cite{Rodejohann:2017vup}, where the CHARM-II and TEXONO data were analyzed with $R$ (and, for TEXONO, $D$) fixed to their SM values: under that assumption a single-polarity measurement can test the Majorana bound, as in the reactor projection shown there. Since new interactions modify the overall rate as well as the shape, we do not make this assumption here.

The degeneracy explains several results below: each MINERvA polarity alone leaves an essentially open band in the $(X,Y)$ plane (figure~\ref{fig:current}); solar (neutrino-only) and reactor (antineutrino-only) data are far less sensitive than accelerator data in both polarities (section~\ref{sec:other}); and DUNE in neutrino mode only is merely comparable in sensitivity to CHARM-II (section~\ref{sec:dune}).

\section{Current constraints}
\label{sec:current}

The Dirac--Majorana test in the $\nu_\mu e$ channel requires spectra in both polarities, which only CHARM-II and MINERvA have measured. We fit these data in the $(X_{\mu e},Y_{\mu e})$ plane and derive bounds on the individual couplings; constraints on GNIs from neutrino--electron scattering more generally have been obtained in refs.~\cite{Lindner:2018kjo,Khan:2019jvr,Escrihuela:2021mwq,Celestino-Ramirez:2025gni}.

\paragraph{CHARM-II.} CHARM-II measured $\nu_\mu e$ and $\bar\nu_\mu e$ scattering in the CERN wide-band beam ($\langle E_\nu\rangle\simeq 20$ GeV)~\cite{Vilain:1993kd,Vilain:1994qy}. We use the unfolded $y$ distributions of ref.~\cite{Vilain:1993kd}, as read from figure~4 of ref.~\cite{Rodejohann:2017vup}, with a free normalization for each polarity, whereas ref.~\cite{Rodejohann:2017vup} fixed it to the SM; correlations among the points are not available and are neglected. Information on the relative normalization is included through the measured ratio of the $\nu_\mu e$ and $\bar\nu_\mu e$ cross sections, which we take from the value $s^2_W=0.2324\pm0.0083$ that CHARM-II extracted from it~\cite{Vilain:1994qy}. In the general framework, and neglecting any $y$ dependence of the CHARM-II acceptance, this ratio is $(A+B+C/3)/(C+B+A/3)$, and the measurement translates into $1.151\pm0.076$. The SM describes these data well, with $\chi^2=2.8$ for nine data points (eight $y$ bins and the ratio).

\paragraph{MINERvA.} MINERvA measured the background-subtracted and efficiency-corrected electron energy spectrum of neutrino--electron scattering in six bins ($0.8$--$2$, $2$--$3$, $3$--$5$, $5$--$7$, $7$--$9$ and $>9$ GeV) in the neutrino mode ($1188$ events)~\cite{MINERvA:2019hhc} and in the antineutrino mode ($798$ events)~\cite{MINERvA:2022vmb} of the NuMI medium-energy beam. We use these data with their joint $12\times12$ covariance matrix~\cite{MINERvA:2022vmb}, and as SM predictions the a priori simulations of the collaboration (appendix~\ref{app:repro}). The neutrino-mode sample consists of $90\%$ $\nu_\mu$, $4\%$ $\bar\nu_\mu$ and $6\%$ $\nu_e+\bar\nu_e$ events, and the antineutrino-mode sample of $70\%$ $\bar\nu_\mu$, $8\%$ $\nu_\mu$ and $22\%$ $\nu_e+\bar\nu_e$ events~\cite{MINERvA:2022vmb}. New interactions modify the $\nu_\mu$ and $\bar\nu_\mu$ components, through the ratio of the predictions for a given $(A,B,C)$ to the SM ones, whereas the $\nu_e$ and $\bar\nu_e$ components are kept at their SM values. The flux normalizations are free within their a priori uncertainties ($7.6\%$ and $7.8\%$, with a correlation of $0.9$). The constraints in the $(X,Y)$ plane do not change for correlations between $0$ and $0.9$, but the MINERvA bounds on individual couplings in table~\ref{tab:couplings} do, e.g.\ $|C_T|<0.098$ instead of $0.114$ for zero correlation. The SM gives $\chi^2=13.3$ for 12 data points, in agreement with refs.~\cite{MINERvA:2019hhc,MINERvA:2022vmb}.

\paragraph{Other data.} Measurements of $\nu_e e$ scattering with decay-at-rest neutrinos at LAMPF and LSND~\cite{Allen:1992qe,LSND:2001akn} involve a single polarity and provide essentially total cross sections. The TEXONO reactor data~\cite{Deniz:2009mu}, used in ref.~\cite{Rodejohann:2017vup}, probe the $\bar\nu_e e$ channel, again with a single polarity; they constrain $(X_{ee},Y_{ee})$ rather than $(X_{\mu e},Y_{\mu e})$, which differ because of the charged-current contribution. None of these data are used here; the $\nu_e e$ channel is discussed in section~\ref{sec:other}.

\paragraph{Results.} Figure~\ref{fig:current}, already introduced in section~\ref{sec:formalism}, shows the 90\% C.L.\ regions ($\Delta\chi^2=4.61$) in the $(X_{\mu e},Y_{\mu e})$ plane, with $R$ profiled. As anticipated in section~\ref{sec:degeneracy}, each MINERvA polarity alone leaves an open band; the combination of both closes it. CHARM-II, whose best fit lies at $X_{\mu e}=0.15$, gives the strongest constraint. The combination of all data has its best fit at $(X_{\mu e},Y_{\mu e})=(0.05,0.15)$, with the SM at $\Delta\chi^2=0.09$, and allows $-0.20\le X_{\mu e}\le0.50$ at 90\% C.L. About $75\%$ of the allowed region lies at $X_{\mu e}>0$, i.e.\ in the region that only Dirac neutrinos can reach, but the data are consistent with Majorana neutrinos: the SM, which lies at the boundary of the Majorana region, is within $\Delta\chi^2=0.09$ of the best fit. CHARM-II alone, the only $\nu_\mu e$ input of ref.~\cite{Rodejohann:2017vup}, allows $-0.28\le X_{\mu e}\le0.55$ in our treatment. The inclusion of MINERvA data reduces the allowed area by about one third. These results are stable against the treatment of the $\nu_e$ component of the MINERvA samples: if it had a tensor coupling at its current bound, $C_T^{ee}=0.28$ (see footnote~\ref{fn:norm}), instead of SM interactions, the best fit would move to $X_{\mu e}=0.03$ and the 90\% C.L.\ range of $X_{\mu e}$ would change by less than $0.02$.

\paragraph{Bounds on individual couplings.} Although the Dirac--Majorana test uses only the shape of the spectra, the same data also constrain the individual couplings once the absolute rates are included. For CHARM-II we add, instead of the ratio, the absolute rates, through the measured $g_V=-0.035\pm0.017$ and $g_A=-0.503\pm0.017$~\cite{Vilain:1994qy}. We compare the predicted cross sections, proportional to $A+B+C/3$ and $C+B+A/3$, with the values implied by these measurements, $4g_L^2+\tfrac43g_R^2$ and $4g_R^2+\tfrac43g_L^2$ with $g_{L,R}=(g_V\pm g_A)/2$, propagating the errors on $g_V$ and $g_A$ as uncorrelated (a correlation of $\pm0.3$ would change the bounds below by at most $0.01$); since rates are compared directly, no choice of sign branch for the couplings is involved; for MINERvA the flux priors provide the rate information. Table~\ref{tab:couplings} gives the resulting 90\% C.L.\ bounds ($\Delta\chi^2=2.71$) on each coupling switched on alone, as a deviation from its SM value. To our knowledge, these are the first bounds on general neutrino interactions that include the MINERvA data. Scalar and pseudoscalar couplings enter only through $C_S^2+D_S^2+C_P^2+D_P^2$ and have identical bounds, and likewise $C_T$ and $D_T$. Our CHARM-II bound $|C_T|<0.132$ agrees well\footnote{\label{fn:norm}Refs.~\cite{Escrihuela:2021mwq,Celestino-Ramirez:2025gni} use $\mathcal{L}\supset -\frac{G_F}{\sqrt2}\,\epsilon_T\,(\bar\nu\sigma_{\mu\nu}(1-\gamma^5)\nu)(\bar e\sigma^{\mu\nu}(1-\gamma^5)e)$, which gives the same recoil spectrum as $C_T = -4\epsilon_T$ in eq.~\eqref{eq:L} for an incoming left-handed neutrino. The single-coupling CHARM-II bound on $\nu_\mu e$ scattering, $\epsilon_T<0.036$, thus corresponds to $C_T<0.144$, and the global bound $\epsilon_T<0.03$ (including LEP) to $C_T<0.12$. In the $\nu_e e$ channel, $\epsilon_T<0.07$ corresponds to $C_T<0.28$.} with the value $0.144$ of ref.~\cite{Escrihuela:2021mwq}, and the combination with MINERvA improves it to $|C_T|<0.100$.\footnote{With the estimate $C_X \sim m_W^2/M_X^2$, these limits correspond to new-physics scales $M_X\gtrsim100$--$250$ GeV, weaker than those obtained for GNIs involving quarks, see e.g.\ refs.~\cite{Lindner:2016wff,CONUS:2021dwh,Ludl:2016ane,KATRIN:2024odq}.}

The MINERvA bounds are strengthened by the deficit of events in neutrino mode with respect to the a priori prediction (1188 versus 1338, about $1.4\sigma$ given the flux uncertainty), which also shifts its vector and axial intervals. To show the size of this effect, table~\ref{tab:couplings} also gives, in parentheses, the bounds that would follow if the data agreed exactly with the SM prediction. The tensor bounds come almost entirely from the rates: omitting the CHARM-II $y$ distributions changes them by less than $0.002$, so that the use of the same CHARM-II events in the shape and rate information has no effect.

\begin{table}[t]
\centering
\begin{tabular}{lccc}
\toprule
Coupling & CHARM-II & MINERvA & combined \\
\midrule
$C_S$, $D_S$, $C_P$, $D_P$ & $<0.81$ & $<0.71$ $(0.81)$ & $<0.60$ $(0.72)$ \\
$C_V$ & $[-0.082,\,0.028]$ & $[-0.006,\,0.148]$ & $[-0.040,\,0.051]$ \\
$D_V$ & $[-0.053,\,0.059]$ & $[-0.119,\,0.006]^\dagger$ & $[-0.065,\,0.031]$ \\
$C_A$ & $[-0.059,\,0.053]$ & $[-0.006,\,0.119]^\dagger$ & $[-0.031,\,0.065]$ \\
$D_A$ & $[-0.028,\,0.082]$ & $[-0.148,\,0.006]$ & $[-0.051,\,0.040]$ \\
$C_T$, $D_T$ & $<0.132$ & $<0.114$ $(0.156)$ & $<0.100$ $(0.114)$ \\
\bottomrule
\end{tabular}
\caption{90\% C.L.\ bounds on the $\nu_\mu e$ couplings of eq.~\eqref{eq:L}, switched on one at a time, as deviations from their SM values; for scalar, pseudoscalar and tensor couplings the bound is on the absolute value. The SM values are $C_V=-D_A=g_V=-0.023$, $C_A=-D_V=g_A=-0.5$, and zero for all other couplings. Numbers in parentheses are the bounds that would be obtained if the measured data coincided exactly with the SM prediction; for MINERvA they differ from the observed bounds because of the deficit of events in neutrino mode (see text). The MINERvA bounds assume a correlation of $0.9$ between the flux normalizations of the two modes. $^\dagger$A second, distant interval, corresponding to sign-flipped couplings, is also allowed by MINERvA alone.}
\label{tab:couplings}
\end{table}

These bounds are much stronger than the constraints in the $(X,Y)$ plane would suggest. The reason is that a tensor coupling also increases $A$ and $C$, and hence the rate; with several couplings present, this increase can be compensated, e.g.\ by a shift of the axial couplings, so that larger values of $X$ remain compatible with the data. Explicit examples are given in table~\ref{tab:bench}.

\section{Solar and reactor neutrinos}
\label{sec:other}

The largest neutrino--electron scattering samples, from solar and reactor neutrinos, are much less suited to the Dirac--Majorana test than accelerator data in both polarities. Solar-neutrino--electron scattering is measured, or will be measured, with large statistics by Borexino, Super-Kamiokande, Hyper-Kamiokande, JUNO and liquid-xenon detectors~\cite{BOREXINO:2018ohr,Super-Kamiokande:2023jbt,Hyper-Kamiokande:2018ofw,JUNO:2015zny,DARWIN:2016hyl,XLZD:2024nsu}. Two features limit these data. First, solar experiments detect only neutrinos (produced as $\nu_e$, and arriving as a mixture of $\nu_e$, $\nu_\mu$ and $\nu_\tau$), so the degeneracy of section~\ref{sec:degeneracy} applies; moreover, only $T$ is measured and the neutrino energy is not reconstructed event by event. Second, in the $\nu_e e$ channel the charged current makes $A$, and hence $R$, about six times larger than in the $\nu_\mu e$ channel, which suppresses $X$ for given couplings. For instance, $C_T=0.27$ gives $X_{ee}=0.03$, but $X_{\mu e}=0.16$. Reactor experiments, which detect only $\bar\nu_e$, suffer from the same two problems. These conclusions assume, as throughout this work, that the normalization $R$ is free; with $R$ fixed to its SM value a single polarity can in principle test the Majorana bound, as in ref.~\cite{Rodejohann:2017vup} (see section~\ref{sec:degeneracy}), but, as shown below, not for couplings allowed by current bounds.

To quantify this, we consider a tensor coupling as a benchmark, since tensor interactions are the only ones that move the SM point into the Dirac-only region at $X>0$ (section~\ref{sec:formalism}), and compute the value needed for a 90\% C.L.\ exclusion of Majorana neutrinos. We impose the physical range of the non-relativistic parameter $D$, $-2\sqrt2\le D/R\le 8/\sqrt3$, which follows from the expression for $D$ given in ref.~\cite{Rodejohann:2017vup} and is the same for Dirac and Majorana neutrinos. We describe approximately a Super-Kamiokande-like and a Hyper-Kamiokande-like $^8$B measurement ($3\times10^4$ and $3\times10^5$ effective events with $3.5\le T\le20$ MeV and a resolution of $0.47\,{\rm MeV}\sqrt{T/{\rm MeV}}$), a JUNO $^8$B measurement ($3\times10^4$ events, $T>2$ MeV, $3\%/\sqrt{T/{\rm MeV}}$ resolution) and a liquid-xenon $pp$ measurement ($2.3\times10^4$ events, $1\le T\le250$ keV, resolution $0.3\,{\rm keV}\sqrt{T/{\rm keV}}$). For these we include an $^8$B ($pp$) flux uncertainty of $3.5\%$ ($1\%$), an energy-scale uncertainty of $0.5\%$ ($0.3\%$ for Hyper-Kamiokande) and an uncorrelated uncertainty of $1\%$ ($0.5\%$) per bin. For the short-baseline reactor experiments CLOUD, TAO and DANSS, whose prospects for neutrino--electron scattering were recently studied in ref.~\cite{Delgadillo:2026ees}, we follow the setups of that reference (ten years of data, $1\le T\le7$ MeV), which give $4\times10^5$--$5\times10^6$ events, and neglect backgrounds and all systematic uncertainties except a 5\% flux normalization, so that the reactor results are optimistic.

\begin{figure}[t]
\centering
\includegraphics[width=0.95\textwidth]{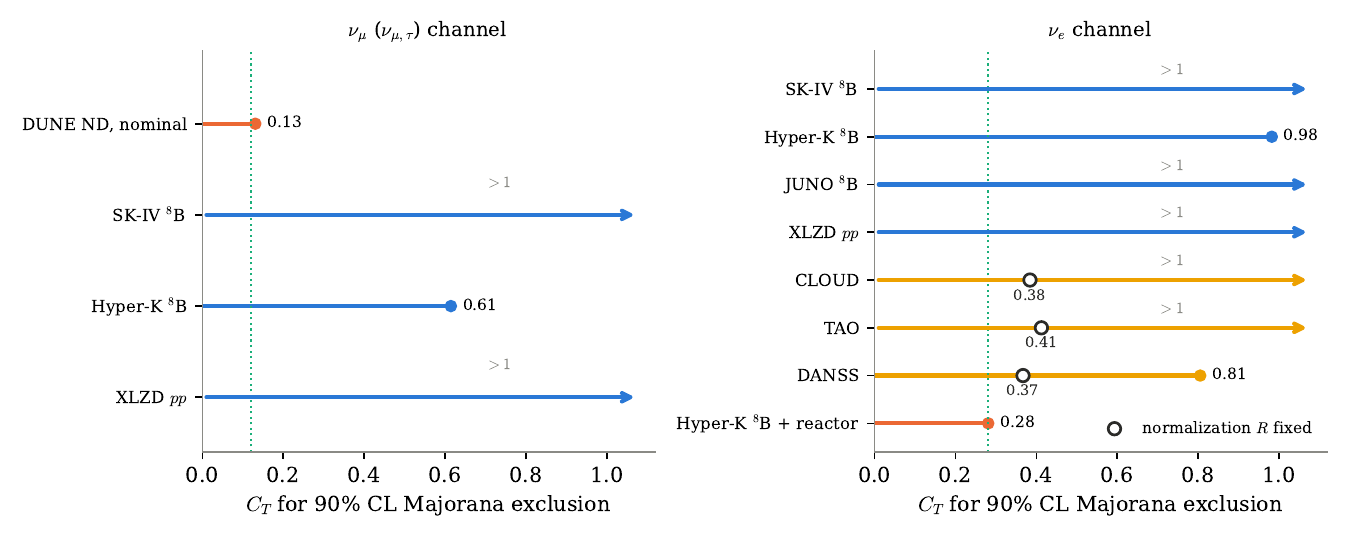}
\caption{Value of a tensor coupling (assumed here as the only new coupling) required for a 90\% C.L.\ exclusion of Majorana neutrinos in the $\nu_{\mu,\tau}$ (left) and $\nu_e$ (right) channels. Arrows indicate no sensitivity for $C_T\le1$; open circles give the result for the reactor experiments of ref.~\cite{Delgadillo:2026ees} if the normalization $R$ is fixed to its true value. Dotted lines: current bounds from ref.~\cite{Escrihuela:2021mwq}. The DUNE entry anticipates the result of section~\ref{sec:dune}.}
\label{fig:other}
\end{figure}

The results are shown in figure~\ref{fig:other}. In the $\nu_{\mu,\tau}$ channel, only Hyper-Kamiokande reaches an exclusion, for $C_T\simeq0.6$, five to six times above current bounds. In the $\nu_e$ channel, Hyper-Kamiokande alone needs $C_T\simeq1$, CLOUD and TAO have no sensitivity for $C_T\le1$, and DANSS needs $C_T\gtrsim0.8$, despite their large samples. With the normalization $R$ fixed to its true value, as in ref.~\cite{Rodejohann:2017vup}, the three reactor experiments would require $C_T\simeq0.37$--$0.41$, still above the current bound $C_T\lesssim0.28$~\cite{Escrihuela:2021mwq}. Only the combination of solar neutrinos with reactor antineutrinos, which breaks the degeneracy of section~\ref{sec:degeneracy}, reaches an exclusion with free normalization: Hyper-Kamiokande combined with a reactor sample of $10^4$ events ($3\le T\le8$ MeV, $2\%$ flux uncertainty) requires $C_T\simeq0.28$, and combined with the much larger samples of CLOUD, TAO or DANSS $C_T\simeq0.27$, at the level of the current bound in both cases. The reach is then limited by the solar measurement and by the charged-current suppression of $X_{ee}$; we have not explored whether, as at DUNE, compensating shifts of the $\nu_e e$ vector and axial couplings could open a window below the current bound. For comparison, DUNE requires $C_T>0.13$ in the same benchmark (section~\ref{sec:dune}). Solar and reactor data thus provide constraints on general neutrino interactions but, in the pure-tensor benchmark, only marginal reach for the test of the nature of neutrinos, from the combined solar--reactor samples.

These results refer to the solar-neutrino program of Hyper-Kamiokande. Its accelerator program runs in both polarities, but at $E_\nu\simeq0.6$ GeV, where the electron angle ($\sim40$ mrad) cannot be resolved event by event in a water Cherenkov detector; from the expected $\nu_e$ charged-current yield of the intermediate water Cherenkov detector we estimate only $\mathcal{O}(10^2)$ neutrino--electron events per polarity, well below the CHARM-II sample.

\section{DUNE}
\label{sec:dune}

The previous sections show that the test has three requirements. First, neutrinos and antineutrinos of the same flavor are needed in practice, because a single polarity is nearly blind to the Dirac-only term (section~\ref{sec:degeneracy}); this disfavors solar and reactor experiments (section~\ref{sec:other}). Second, the samples must be large, since the Dirac--Majorana difference is a modest distortion of the spectrum that must be measured with percent-level precision: CHARM-II and MINERvA have both polarities, but only a few thousand events, and they leave a large region undecided (section~\ref{sec:current}). Third, the inelasticity $y$ should be reconstructed for each event, which requires measuring the direction of the recoil electron as well as its energy. The DUNE near detector is the only planned facility that meets all three requirements: it will be exposed to an intense wide-band beam in both horn polarities, collecting of the order of $10^4$ neutrino--electron events in each, and its liquid-argon detector can measure the electron angle with a precision of a few milliradians. The accelerator program of Hyper-Kamiokande also runs in both polarities, but at lower energy, with a smaller near detector sample and without event-by-event reconstruction of $y$ (section~\ref{sec:other}).

\subsection{Set-up}
The DUNE near detector will be exposed to the LBNF beam running with forward (FHC, $\nu_\mu$) and reverse (RHC, $\bar\nu_\mu$) horn current. Neutrino--electron scattering is planned as a standard candle for flux determination~\cite{Marshall:2019vdy,DUNE:2021tad} and
for measuring
the weak mixing angle~\cite{deGouvea:2019wav}; we use it instead, together with an agnostic treatment of the flux, to measure $(X_{\mu e},Y_{\mu e})$. Its sensitivity to general neutrino interactions has been studied in refs.~\cite{Bischer:2018zcz,Melas:2023olz}. Our description, at the level appropriate for a phenomenological study, is as follows:
\begin{itemize}
\item $\simeq120$ neutrino--electron events per ton-year of FHC running on axis at 1.2~MW~\cite{Marshall:2019vdy,Mathur:2021trm}, with an assumed RHC/FHC rate ratio of $0.82$. As \emph{nominal} exposure we take the baseline of the near detector design report~\cite{DUNE:2021tad}: a fiducial volume of 60~t for this measurement, with 50\% of the time spent off axis for DUNE-PRISM, i.e.\ an effective 30~t, and five years of the 1.2~MW beam in each polarity. This gives a total of $1.8\times10^4$ FHC and $1.5\times10^4$ RHC events, $85\%$ of them $\nu_\mu e$ and $\bar\nu_\mu e$ events (see below); ref.~\cite{DUNE:2021tad} quotes $\simeq2.2\times10^4$ neutrino--electron events of all flavors for the FHC run. We also consider an \emph{ultimate} exposure twice as large, corresponding to the same running time with the 2.4~MW beam planned for DUNE~\cite{DUNE:2020jqi}, or to ten years per polarity at 1.2~MW. Since the analysis is close to statistics-dominated, results for other exposures can be estimated from $\sigma_X\propto N^{-1/2}$;
\item an on-axis flux peaked at $\simeq2.5$ GeV; events are binned in reconstructed electron energy ($E_e>0.5$ GeV) and angle ($\theta_e<60$ mrad), with $5\%$ energy and $4$ mrad angular resolution~\cite{Marshall:2019vdy}; the angle allows $y$ to be reconstructed event by event;
\item three additional contributions to the event sample. First, wrong-sign events, i.e.\ $\bar\nu_\mu$ in the neutrino beam ($5\%$ of the events) and $\nu_\mu$ in the antineutrino beam ($20\%$); since they involve the same couplings, they are described by the same $(A,B,C)$, with $A\leftrightarrow C$. Second, scattering of the $\nu_e$ component of the beam on electrons ($5\%$ of the events); because the new couplings considered here are those of $\nu_\mu$, these events are taken to follow the SM prediction, with a $5\%$ normalization uncertainty. Third, a background from other processes ($10\%$ of the events, broad in angle, with a $10\%$ normalization uncertainty);
\item a flux normalization free in each of 11 bins of true neutrino energy and each polarity, and a $2\%$ uncorrelated uncertainty in each analysis bin.
\end{itemize}
The DUNE-PRISM off-axis runs would add further, lower-energy neutrino--electron events, which we conservatively neglect. Since the flux is left free bin by bin, the analysis relies only on the shape of the $y$ distribution in each energy bin, and is independent of the use of neutrino--electron scattering to determine the flux. Further details of the binning and of the likelihood are given in appendix~\ref{app:repro}.

\begin{table}[t]
\centering
\begin{tabular}{lccc}
\toprule
Variation & $\sigma_X$ & $X_{3\sigma}$ & $3\sigma$ fraction \\
\midrule
Baseline & 0.022 & 0.079 & $82\%$ \\
No contamination or background & 0.018 & 0.066 & $86\%$ \\
Background $30\%$ & 0.027 & 0.100 & $77\%$ \\
Wrong sign $10\%$ / $30\%$ & 0.022 & 0.081 & $82\%$ \\
Angular resolution 8 mrad & 0.031 & 0.120 & $73\%$ \\
4 mrad $\oplus$ 10 mrad$\cdot$GeV$/E_e$ & 0.028 & 0.104 & $76\%$ \\
Energy resolution $10\%$ & 0.022 & 0.079 & $82\%$ \\
Uncorrelated uncertainty $5\%$ & 0.025 & 0.091 & $79\%$ \\
Flux with $8\%$ prior per bin & 0.021 & 0.078 & $83\%$ \\
$0.4\times$ nominal exposure & 0.033 & 0.128 & $71\%$ \\
Ultimate exposure ($2\times$ nominal) & 0.016 & 0.056 & $88\%$ \\
FHC only, $3.6\times10^4$ events & 0.082 & 0.356 & $19\%$ \\
\bottomrule
\end{tabular}
\caption{Stability of the DUNE sensitivity: the baseline corresponds to the nominal exposure; $\sigma_X$ is the expected uncertainty on $X_{\mu e}$ for a SM-like truth; $X_{3\sigma}$ is the true value of $X_{\mu e}$ above which Majorana neutrinos are excluded at $3\sigma$, and the last column gives the fraction of the Dirac-only region allowed by current spectral data ($X_{\mu e}>0$, figure~\ref{fig:current}) with $X_{\mu e}>X_{3\sigma}$.}
\label{tab:robust}
\end{table}

\subsection{Results}
For a true point with $X_{\mu e}=0$ the expected uncertainty is $\sigma_X=0.022$. With FHC data alone it would be $\sigma_X=0.082$ even with twice the nominal FHC sample ($3.6\times10^4$ events), comparable to the current constraint from CHARM-II: the RHC run is essential. Table~\ref{tab:robust} shows the stability of the result under variations of the assumptions; with both polarities, $\sigma_X$ stays between $0.016$ and $0.033$, and the fraction of the Dirac-only region allowed by current spectral data in which Majorana neutrinos would be excluded at $3\sigma$ between $71\%$ and $88\%$. The largest effects come from the angular resolution and the exposure. Without antineutrinos this fraction drops to $19\%$.

To quantify the sensitivity to the nature of neutrinos, we compute, for a given true point, the minimum $\Delta\chi^2$ over the Majorana region~\eqref{eq:maj}, using as data the expectation for the true point (so that the minimum over the full Dirac region vanishes) and profiling the same nuisance parameters in both fits. For true points defined in the $(X,Y)$ plane, the normalization $R$ is chosen so that the neutrino-mode event rate equals the SM one; for the benchmark points of section~\ref{sec:bench}, the rates follow from the couplings. We convert $\Delta\chi^2$ into confidence levels with the two-parameter thresholds $4.61$, $11.83$ and $28.74$; since near $X=0$ the Majorana region is bounded by the single condition $X\le0$, one-sided one-parameter thresholds would apply there, and our convention is conservative.

\begin{figure}[t]
\centering
\includegraphics[width=\textwidth]{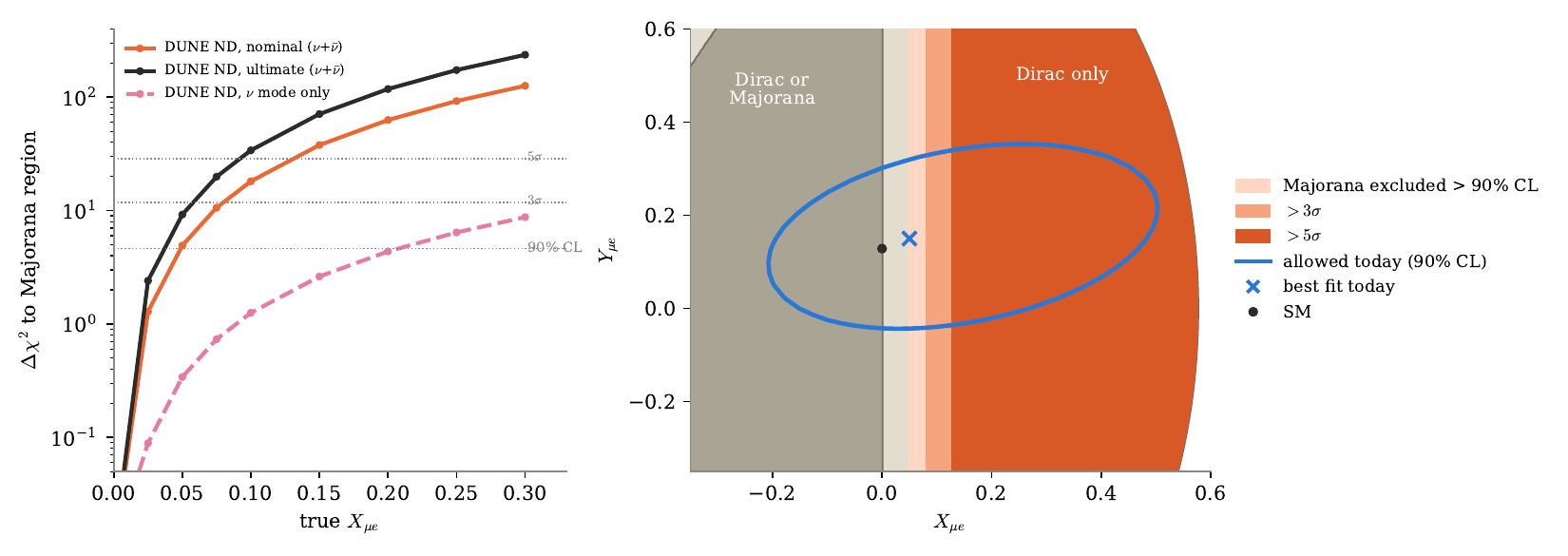}
\caption{Left: minimum $\Delta\chi^2$ over the Majorana region as a function of the true $X_{\mu e}$ (with $Y_{\mu e}$ at its SM value) for DUNE with the nominal (orange) and ultimate (black) exposures, and with $3.6\times10^4$ events in neutrino mode only (dashed). The dotted horizontal lines mark the two-parameter thresholds $\Delta\chi^2=4.61$, $11.83$ and $28.74$ (90\% C.L., $3\sigma$ and $5\sigma$). Right: true points for which DUNE (nominal exposure) would exclude Majorana neutrinos at more than 90\% C.L., $3\sigma$ and $5\sigma$ with these thresholds, compared with the region allowed by current data (blue, 90\% C.L.).}
\label{fig:dune}
\end{figure}

Figure~\ref{fig:dune} (left) shows this minimum $\Delta\chi^2$ as a function of the true $X_{\mu e}$; it is practically independent of $Y_{\mu e}$ and, for small $X_{\mu e}$, grows as $(X_{\mu e}/0.022)^2$. With the nominal exposure, Majorana neutrinos would be excluded at 90\% C.L., $3\sigma$ and $5\sigma$ for $X_{\mu e}>0.048$, $0.079$ and $0.127$, respectively (0.033, 0.056 and 0.091 with the ultimate exposure). As shown in figure~\ref{fig:dune} (right), this covers most of the region allowed today by the spectral shapes (figure~\ref{fig:current}; rate measurements and the LEP bound further restrict its periphery): of its Dirac-only part ($X_{\mu e}>0$), weighted uniformly in the $(X_{\mu e},Y_{\mu e})$ plane, $90\%$, $82\%$ and $71\%$ would lead to an exclusion of Majorana neutrinos at 90\% C.L., $3\sigma$ and $5\sigma$ ($93\%$, $88\%$ and $79\%$ with the ultimate exposure). If the true point coincided with today's best fit, Majorana neutrinos would be excluded at about 90\% C.L.

These thresholds change by less than $0.003$ in the slices $Y_{\mu e}=-0.10$ and $0.40$, so that the cut in $X_{\mu e}$ reproduces the full two-dimensional criterion over the region allowed today. They are also insensitive to the $\nu_e$ component of the beam: a tensor coupling at its current bound, $C_T^{ee}=0.28$, in the $\nu_e e$ events, which the fit assumes to follow the SM, shifts the fitted $X_{\mu e}$ for a SM truth by $0.15\,\sigma_X$.

\subsection{Benchmark points}
\label{sec:bench}
To illustrate that the relevant region is populated by explicit sets of couplings, table~\ref{tab:bench} gives benchmark points with a $\nu_\mu e$ tensor coupling $C_T$, which is only possible for Dirac neutrinos, together with shifts $\Delta g_{L,R}$ of the couplings $g_{L,R}$, i.e.\ additional new-physics contributions to the vector and axial couplings. Unlike the illustrative points of ref.~\cite{Rodejohann:2017vup}, which were defined directly in the $(X,Y)$ plane, these benchmarks correspond to explicit sets of couplings that satisfy the laboratory constraints imposed in this analysis, with LEP implemented through the quadratic approximation below. For each $C_T$, $\Delta g_{L,R}$ are chosen to minimize the $\chi^2$ of the current data of section~\ref{sec:current} plus the Borexino $^7$Be rate~\cite{BOREXINO:2018ohr}, subject to the bound from the LEP measurement of $e^+e^-\to\nu\bar\nu\gamma$, which we take as $8\Delta g_L^2+8\Delta g_R^2+4C_T^2\le32\,(0.163)^2$ in our normalization~\cite{Escrihuela:2021mwq}; the coefficient of the tensor term is twice the one obtained from the operator of ref.~\cite{Escrihuela:2021mwq}, since our Dirac tensor operator produces both chiralities of the final neutrino pair at LEP. We neglect the interference of $\Delta g_{L,R}$ with the SM amplitude at LEP2 energies; for the largest benchmark this interference could be comparable to the quadratic terms. The benchmarks are also subject to $|\Delta g_L+\Delta g_R|\le0.03$, a conservative proxy for the oscillation constraints on vector non-standard interactions~\cite{Farzan:2017xzy}.

\begin{table}[t]
\centering
\begin{tabular}{cccccccc}
\toprule
 & & & & & & & Majorana excluded at \\
 & $C_T$ & $\Delta g_L$ & $\Delta g_R$ & $X_{\mu e}$ & $Y_{\mu e}$ & $\Delta\chi^2_{\rm now}$ & DUNE nominal / ultimate \\
\midrule
\textcolor{bpA}{$\bigstar$} & 0.15 & $+0.0347$ & $-0.0383$ & 0.077 & 0.154 & 0.05 & $2.7\sigma$ (9.8) / $3.9\sigma$ (18.4) \\
\textcolor{bpB}{$\blacksquare$} & 0.20 & $+0.0514$ & $-0.0580$ & 0.144 & 0.165 & 0.36 & $5.2\sigma$ (31.1) / $7.4\sigma$ (58.5) \\
\textcolor{bpC}{$\blacktriangle$} & 0.25 & $+0.0746$ & $-0.0864$ & 0.238 & 0.179 & 1.16 & $>8\sigma$ (76.3) / $>8\sigma$ (144) \\
\textcolor{bpD}{$\blacklozenge$} & 0.30 & $+0.1067$ & $-0.1297$ & 0.363 & 0.195 & 2.74 & $>8\sigma$ (159) / $>8\sigma$ (299) \\
\bottomrule
\end{tabular}
\caption{Benchmark points; the symbols are those of figure~\ref{fig:benchmarks}. $\Delta\chi^2_{\rm now}$ is relative to the global minimum of the current data of section~\ref{sec:current} (CHARM-II spectra and cross-section ratio, MINERvA), without the Borexino rate used in the fit of $\Delta g_{L,R}$. The last column gives the significance (two parameters) with which DUNE would exclude Majorana neutrinos if the true couplings were those of the benchmark, i.e.\ the minimum $\Delta\chi^2$ over the Majorana region (given in parentheses) converted to Gaussian standard deviations. Values above $8\sigma$ are not quoted, since at that level they depend on the extreme tails of the $\chi^2$ distribution and exceed the precision of our simplified description of DUNE. All points satisfy the quadratic LEP constraint from $e^+e^-\to\nu\bar\nu\gamma$, $8\Delta g_L^2+8\Delta g_R^2+4C_T^2\le32\,(0.163)^2$ (saturated at $13\%$, $24\%$, $42\%$ and $69\%$, respectively), and $|\Delta g_L+\Delta g_R|\le0.03$.}
\label{tab:bench}
\end{table}

\begin{figure}[t]
\centering
\includegraphics[width=0.82\textwidth]{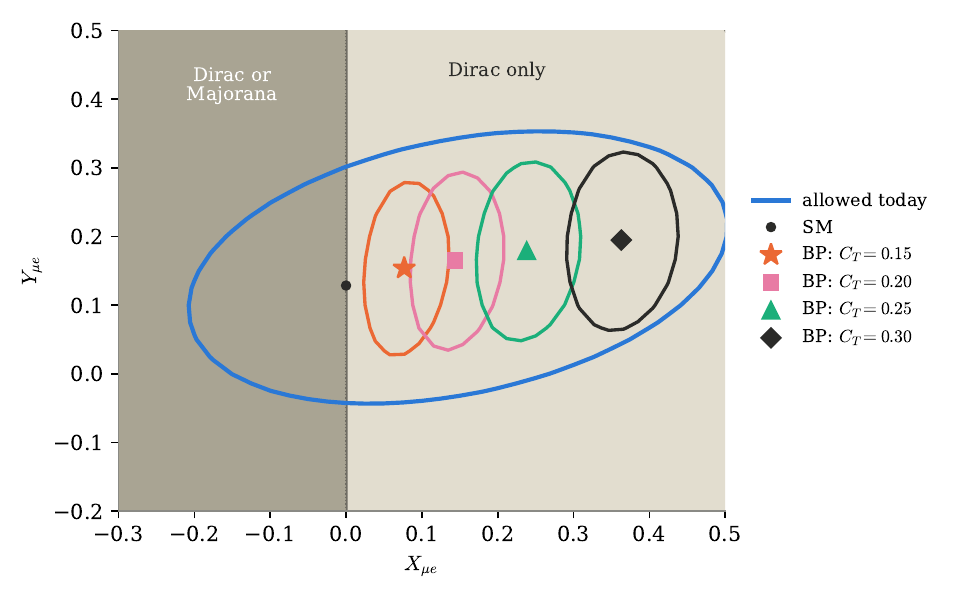}
\caption{Benchmark points of table~\ref{tab:bench} (symbols) and the corresponding 90\% C.L.\ regions expected at DUNE with the nominal exposure, compared with the region allowed today (blue).}
\label{fig:benchmarks}
\end{figure}

The preferred shifts are of axial type, $\Delta g_L\simeq-\Delta g_R$, and compensate the increase of the rate due to the tensor coupling. Points with $C_T$ up to $0.30$ are compatible with current data ($\Delta\chi^2\le2.74$), and remain so when the absolute CHARM-II rates used in table~\ref{tab:couplings} are included ($\Delta\chi^2\le3.1$ relative to the SM). For $C_T=0.15$, $0.20$ and $0.25$, DUNE would exclude Majorana neutrinos at $2.7\sigma$, $5.2\sigma$ and more than $8\sigma$, respectively, with the nominal exposure (figure~\ref{fig:benchmarks}).

If instead $C_T$ is the only new coupling, DUNE would need $C_T>0.13$ ($0.11$) for a 90\% C.L.\ exclusion with the nominal (ultimate) exposure, values already excluded by the bound $|C_T|<0.100$ of table~\ref{tab:couplings} (and in tension with $C_T\lesssim0.12$--$0.14$ from refs.~\cite{Khan:2019jvr,Escrihuela:2021mwq}). A signal at DUNE therefore requires, as in our benchmark points, other couplings that compensate the increase of the rate due to the tensor.

The bounds quoted above, as well as the Borexino and LEP constraints used for the benchmark points, rely on measured rates, that is, on the overall normalization of the cross section, which the Dirac--Majorana test itself does not use. This is consistent: the test is a statement about the shape of the recoil spectrum in both polarities, and is therefore independent of the normalization; the rates, on the other hand, limit the size of the couplings and thus how far from the SM the true point can lie. In fact, a shape-only fit to current data barely constrains a pure tensor coupling ($\Delta\chi^2\simeq1.2$ relative to the SM for $C_T=0.3$, with the data of section~\ref{sec:current}). Our use of rate-based bounds is therefore conservative: it restricts the assessment of DUNE to couplings allowed by the data considered here, while the projected DUNE sensitivity itself, with the flux free in each energy bin, comes from the spectral shape alone.

The constraints imposed on our benchmark points are laboratory constraints. If neutrinos are Dirac particles, interactions of the strength probed at DUNE would also bring the right-handed neutrinos into thermal equilibrium in the early universe, and they would then contribute to the effective number of relativistic species, $N_{\rm eff}$. The resulting bounds on effective interactions involving right-handed neutrinos~\cite{Luo:2020sho,Luo:2020fdt} are much stronger than the laboratory ones. They rely, however, on the assumption of a standard thermal history at temperatures of a few MeV and above, which is not directly tested, and they do not apply in the same way to the other interpretations of $X>0$ discussed in section~\ref{sec:beyond}. In a standard thermal history, in particular, the Dirac benchmark points of table~\ref{tab:bench} would be excluded by $N_{\rm eff}$. Here we focus on laboratory searches, which are free of these assumptions; a positive signal at DUNE would in turn have important cosmological implications.

\section{\texorpdfstring{Beyond flavor conservation: what a positive $X$ would mean}{Beyond flavor conservation: what a positive X would mean}}
\label{sec:beyond}

The analysis above assumes lepton-flavor-conserving GNIs. Without this assumption, the spectrum of flavor-inclusive neutrino--electron scattering cannot distinguish Dirac from Majorana neutrinos at all, as anticipated in ref.~\cite{Bischer:2018zcz}. For massless neutrinos, the vector and axial couplings do not interfere with the scalar, pseudoscalar and tensor ones~\cite{Rodejohann:2017vup}: the former leave the helicity of the neutrino unchanged, while the latter flip it. The coefficients $A$, $B$ and $C$ are therefore sums of two independent contributions. The first, from vector and axial couplings, can be reproduced by Majorana neutrinos, since for an incoming left-handed neutrino the vector and axial structures are equivalent and the latter is allowed. The second, from scalar, pseudoscalar and tensor couplings, can be moved, for Majorana neutrinos, into a flavor off-diagonal channel such as $\nu_\mu e\to\nu_\tau e$, where scalar and pseudoscalar couplings are symmetric and tensor couplings antisymmetric in flavor, but all are allowed. Since the outgoing flavor is summed over, any Dirac spectrum, including one with $X>0$, can be reproduced in this way.

A measurement of $X>0$ would nevertheless remain significant. It requires a tensor interaction that flips the helicity of the outgoing neutral fermion, and there are only three ways to obtain it:
\begin{itemize}
\item \emph{Dirac neutrinos}, the outgoing state being the right-handed component of the neutrino;
\item a \emph{new light neutral fermion} produced in the final state, such as a sterile neutrino (see ref.~\cite{Chen:2021uuw} for constraints on general interactions of this type);
\item \emph{Majorana neutrinos with interactions that violate both lepton flavor and lepton number}, the outgoing state being an antineutrino of a different flavor.
\end{itemize}
In the last case, the required lepton-number-violating four-fermion contact interactions cannot arise at dimension six with SM fields alone~\cite{Bischer:2018zcz}; whereas the dimension-five Weinberg operator generates a Majorana mass, contact operators of the relevant type first appear at dimension seven~\cite{Cai:2017jrq}. An effect of Fermi strength, as in our benchmark points, would then point to new physics at a low scale, which would probably manifest itself in other processes as well. The Dirac interpretation is in this sense the most economical one, but a positive $X$ would in any case establish either the Dirac nature of neutrinos, a new light state, or lepton-number violation.

Finally, the emission of additional light invisible particles, or higher-order processes with missing energy, would modify the spectrum beyond eq.~\eqref{eq:xsec}. The reconstruction of $y$ at DUNE relies on two-body kinematics. Additional invisible mass in the final state moves the electron to smaller angles at fixed energy, so that such events remain within the elastic envelope $E_e\theta_e^2\lesssim2m_e$ and can distort the fitted $y$ distribution. A positive fitted $X$ would therefore have to be confirmed by checking the consistency of the fit across energy and angle bins and by testing explicit alternative templates.

Within the SM, QED radiative corrections, including real photon emission, modify the recoil spectrum at the percent level~\cite{Tomalak:2019ibg}. This matters at the precision expected at DUNE: in a template-distortion test, an unmodeled distortion of the spectrum that varies by $2\%$ between $y=0$ and $y=1$, linearly or logarithmically in $y$, shifts the fitted $X_{\mu e}$ for a SM truth by $0.6$--$1.4\,\sigma_X$. The radiative corrections, which we do not include, must therefore be part of the templates of an experimental analysis; their theoretical uncertainty is much smaller~\cite{Tomalak:2019ibg}.

\section{Conclusions}
\label{sec:conclusions}

The Dirac or Majorana nature of neutrinos, tied to the origin of their masses and to the conservation of lepton number, is one of the most pressing open questions in particle physics. In the presence of general neutrino interactions, neutrino--electron scattering offers a way to probe the Dirac nature of neutrinos through a spectral measurement yielding $X>0$. This conclusion assumes lepton-flavor-conserving interactions; without this assumption, a positive $X$ would establish either Dirac neutrinos, a new light neutral fermion, or lepton-number violation (section~\ref{sec:beyond}).

We have shown that this test in practice requires neutrinos and antineutrinos of the same flavor: in a single polarity, the spectral term that only Dirac neutrinos can produce is almost exactly mimicked, at the same rate, by a change of the terms allowed for Majorana neutrinos. Current CHARM-II and MINERvA data are consistent with Majorana neutrinos, but also allow a large region that only Dirac neutrinos can reach; including the absolute rates, they also give improved bounds on the individual couplings, the first to include MINERvA data. Solar and reactor experiments, despite their large statistics, would need a tensor coupling at least as large as current bounds allow. The DUNE near detector, running in both horn polarities, would measure $X_{\mu e}$ several times better than today, independently of the flux, and would exclude Majorana neutrinos at $5\sigma$ over most of the Dirac-only region allowed by current spectral data. Our results thus provide a further physics case for running DUNE in both neutrino and antineutrino modes and for a dedicated analysis of the neutrino--electron $y$ distribution at its near detector.

\section*{Acknowledgments}
During this work we used AI tools for literature searches, for writing and running the code used in the analysis, and for drafting and revising the manuscript. The authors take full responsibility for the content of this paper.

\appendix
\section{Inputs for reproducing the analysis}
\label{app:repro}

\paragraph{MINERvA.} Table~\ref{tab:minerva} lists the measured event numbers and the a priori SM predictions used in section~\ref{sec:current}. The data and covariance matrix are taken from table~III of ref.~\cite{MINERvA:2019hhc} and table~IV of ref.~\cite{MINERvA:2022vmb}; the inverse muon decay bin is not used, and we add only the two flux normalizations described in section~\ref{sec:current}. The predictions were read from figure~12 of ref.~\cite{MINERvA:2019hhc}, via the constrained histogram and the constrained-to-unconstrained ratio, and from figure~6 of ref.~\cite{MINERvA:2022vmb}, via the data/simulation ratio for the last bin, which includes $E_e>20$ GeV; they are normalized to the quoted a priori totals of $1338$ and $838$ events~\cite{MINERvA:2022vmb}. The ratios of the predictions for given $(A,B,C)$ to the SM ones are computed with an $8\%$ energy resolution and the flux $\phi(E)\propto\epsilon^3e^{-4\epsilon/7.5}+0.02\,e^{-\epsilon/15}$, $\epsilon=E/{\rm GeV}$, for $0.8\le\epsilon\le60$, the same for both modes.

\begin{table}[h]
\centering
\begin{tabular}{lcccccc}
\toprule
$E_e$ [GeV] & 0.8--2 & 2--3 & 3--5 & 5--7 & 7--9 & $>9$ \\
\midrule
neutrino mode, data & 329.7 & 200.9 & 310.0 & 167.6 & 78.8 & 101.5 \\
neutrino mode, SM & 342.4 & 241.8 & 360.2 & 192.1 & 71.4 & 130.1 \\
antineutrino mode, data & 218.0 & 133.3 & 247.6 & 97.1 & 47.7 & 54.6 \\
antineutrino mode, SM & 249.9 & 159.6 & 214.5 & 105.4 & 39.1 & 69.8 \\
\bottomrule
\end{tabular}
\caption{MINERvA neutrino--electron events (efficiency corrected, background subtracted)~\cite{MINERvA:2019hhc,MINERvA:2022vmb} and the a priori SM predictions used in this work.}
\label{tab:minerva}
\end{table}

\paragraph{DUNE.} The neutrino flux is modeled as $\phi(E)\propto \epsilon^{3}e^{-4\epsilon/3.3}+0.02\,e^{-\epsilon/8}$, with $\epsilon=E/{\rm GeV}$ and $0.3\le \epsilon\le30$, for both polarities. The free flux normalizations refer to the true-energy bins with edges $0.3$, $1.5$, $2$, $2.5$, $3$, $3.5$, $4$, $5$, $6$, $8$, $12$ and $30$ GeV. Events are binned in reconstructed electron energy, with edges every $0.25$ GeV from $0.5$ to $4$ GeV, every GeV from $4$ to $10$ GeV, and at $15$ and $30$ GeV, and in reconstructed angle, in bins of $4$ mrad from $0$ to $60$ mrad. The same flux shape is used for the right-sign, wrong-sign and $\nu_e$ components. The detector response is a Gaussian smearing of the true electron energy and a two-dimensional Gaussian smearing of the electron direction (so that the reconstructed polar angle is always positive), with the resolutions of section~\ref{sec:dune}. The background is flat in angle between $0$ and $60$ mrad and falls as $e^{-E_e/3\,{\rm GeV}}$ in energy. The likelihood is a Gaussian $\chi^2$ in each analysis bin with variance $\mu+(0.02\,\mu)^2$, where $\mu$ is the expected number of events for the true point; bins with $\mu<0.5$ are dropped. Both the variances and the set of bins are fixed by the true point and do not change during the minimization. The nuisance parameters are the flux normalizations (one per true-energy bin and polarity, unconstrained) and the normalizations of the $\nu_e e$ and background contributions (one per polarity, with $5\%$ and $10\%$ Gaussian priors). The overall normalization $R$ is degenerate with the flux normalizations and does not affect the minimum of the $\chi^2$. As a closure test, a fit to the SM expectation returns $\chi^2=0$ at the SM point.


\end{document}